\documentclass[11pt,reqno]{amsart}
\usepackage[T1]{fontenc}
\usepackage{lmodern}
\usepackage[letterpaper,textwidth=5.95in,textheight=8.45in,centering]{geometry}
\usepackage{amsmath,amssymb}
\usepackage{booktabs}
\usepackage[hidelinks,pdfusetitle]{hyperref}
\newtheorem{theorem}{Theorem}[section]
\newtheorem{lemma}[theorem]{Lemma}
\newtheorem{corollary}[theorem]{Corollary}
\newtheorem{proposition}[theorem]{Proposition}
\theoremstyle{definition}

\theoremstyle{remark}

\numberwithin{equation}{section}
\newcommand{\R}{\mathbb R}

\newcommand{\Z}{\mathbb Z}

\newcommand{\norm}[1]{\lVert#1\rVert}
\newcommand{\abs}[1]{\lvert#1\rvert}

\newcommand{\doi}[1]{\href{https://doi.org/#1}{\nolinkurl{doi:#1}}}
\newcommand{\eprint}[1]{\href{https://arxiv.org/abs/#1}{\nolinkurl{arXiv:#1}}}
\allowdisplaybreaks[1]

\newcommand{\B}{B_{\ell_p}}

\newcommand{\del}{\boldsymbol\delta}
\newcommand{\T}{T_\sigma}
\newcommand{\err}{e(\T,\del)}
\newcommand{\logt}{\log_2}

\newcommand{\rad}{\operatorname{rad}}
\newcommand{\NA}{\mathrm{non}}
\newcommand{\AD}{\mathrm{ad}}

\title[Recovering smooth signals]{Recovering Smooth Signals from Noisy Adaptive Measurements}
\author{Andrew Gao}
\author{William Gao}
\thanks{Both authors are at Stanford University.}
\date{}
\hypersetup{pdfauthor={Andrew Gao and William Gao},pdftitle={Recovering Smooth Signals from Noisy Adaptive Measurements}}

\begin{document}
\begin{abstract}
Suppose one of $n$ adaptive continuous measurements is exact
and each of the others has error at most $1/2$ on a scale of $[-1,1]$.
For the unit ball of $H^1_0(0,\pi)$ with the derivative norm,
the optimal worst-case $L^2$ recovery error is of order $1/n$
if the exact measurement comes first and $2^{-n}$ if it comes last.
We determine the error for any prescribed sequence of precisions.
In particular, when every error is at most $\delta$, the optimal
error is of order $[L\log_2(1+2^n/L)]^{-1}$, where $L=\log_2(1/\delta)$.
Our lower bound matches Colbrook's upper bound uniformly for
$n\ge1$ and $0<\delta\le1/2$. The proof finds a large set of signals
that admit a common initial sequence of answers and bounds how
finely the remaining measurements can distinguish them.
We extend the result to diagonal operators on $\ell_p$ with
doubling diagonals and formalize the two-sided equal-precision
estimate for the Sobolev ellipsoid in Lean.
\end{abstract}
\maketitle

\section{Introduction}

How much does one gain by increasing the precision of an adaptive
measurement? For the operator
\[
                    Tx=(x_1,x_2/2,x_3/3,\ldots)
\]
on the unit ball of $\ell_2$, the error after $n$ continuous measurements
decreases like $1/n$ at any fixed positive noise level less than one.
With exact measurements it decreases like $2^{-n}$, by
\cite{KNU,KNPU} and \cite[Theorem 7]{Ull}. The constants in the
first assertion must therefore depend on the noise level.

We use the model of Krieg, Novak, Plaskota and Ullrich~\cite{KNPU}.
Let $X$ be a nonempty metric space and $S:X\to Y$ a map into a metric space.
Fix an integer $n\ge0$. For each $1\le i\le n$ and $h\in\R^{i-1}$ we may choose any continuous
function $\lambda_i(\,\cdot\,,h):X\to[-1,1]$. No regularity is
required in $h$. Given $\del=(\delta_1,\ldots,\delta_n)\in[0,1)^n$,
a vector $y\in\R^n$ is admissible at $x$ if
\begin{equation}\label{eq:legal}
 |y_i-\lambda_i(x,y_1,\ldots,y_{i-1})|\le\delta_i
 \qquad (1\le i\le n).
\end{equation}
Thus the answers may lie outside $[-1,1]$. For an arbitrary reconstruction
$\phi:\R^n\to Y$ the error is the supremum of $d_Y(Sx,\phi(y))$ over
all admissible pairs $(x,y)$. We write $e(S,\del)$ for the infimum
of this error over all such deterministic algorithms. An algorithm using fewer than $n$ measurements may be padded
with constant queries. If every
$\delta_i=\delta$, we write $e_n(S,\delta)$.

\begin{theorem}\label{thm:sob}
Let $X$ be the closed unit ball of real $\ell_2$ with its norm topology
and $Y=\ell_2$. For all $n\ge1$ and $0<\delta\le1/2$,
\begin{equation}\label{eq:joint}
 \frac{1}{8320 Z}\le e_n(T,\delta)\le\frac{66}{Z},
 \qquad
 Z=L\logt(1+2^n/L),\quad L=\logt(1/\delta).
\end{equation}
\end{theorem}

The image of $X$ is the Sobolev ellipsoid
$\{z:\sum_{j\ge1}j^2z_j^2\le1\}$. Equivalently, in the normalized
sine basis on $(0,\pi)$ the task is to recover a function in the unit
ball of $H^1_0(0,\pi)$ in the $L^2$ norm, with the derivative norm on
the input space.

Krieg et al.~\cite[Theorems 2 and 3, \S5.2]{KNPU} compare noisy
information with entropy numbers and raise the problem of continuous
measurements of infinite-dimensional diagonals. For the Sobolev ellipsoid, the question is how the
error depends jointly on the number of measurements and their
precision~\cite{Problem}. Colbrook~\cite[Theorem 1.1]{Colbrook}
proved the upper bound $256/Z$.
Together with the known lower bounds this settled the order when
$L\le 2^{n/2}$ and when $L\ge 2^n$. For instance, at $L=2^n/n$ the
lower bounds of orders $1/(nL)$ and $2^{-n}$ both give $2^{-n}$,
whereas \eqref{eq:joint} gives
\[
                         \frac{n}{2^n\logt(1+n)}
\]
up to constant factors. We give a lower bound valid throughout this
transition. The constants in \eqref{eq:joint} are those of the
formalization. They are not intended to be optimal.

The two endpoint arguments use different features of the measurements.
Continuity forces some large fibers, while noise allows the adversary
to restrict each answer to a finite set. We apply the continuity
argument to the first $t$ measurements and the counting argument to
the last $n-t$. The best choice of $t$ depends on the entire sequence
of error bounds.

\subsection{Unequal precisions}
For $1\le p\le\infty$, let $\B$ denote the closed unit ball of
real $\ell_p$. Given a nonincreasing sequence $\sigma$ of nonnegative
numbers, put
\[
               \T:\B\to\ell_p,\qquad (\T x)_j=\sigma_jx_j .
\]
For $1\le i\le n$ set $M_i=\lceil1/\delta_i\rceil$ if $\delta_i>0$
and $M_i=\infty$ otherwise. Define
\begin{equation}\label{eq:D}
 B_t=\sum_{i=t+1}^n\logt M_i,\qquad
 D=\min_{0\le t\le n}(2^t+B_t),
\end{equation}
where $B_n=0$. In particular, $1\le D\le 2^n$, even when some
measurements are exact.

\begin{theorem}\label{thm:diag}
For every such $\sigma$, $p$ and $\del$,
\begin{equation}\label{eq:general}
                      \err\ge\frac{\sigma_{\lceil4D\rceil}}{16}.
\end{equation}
If $\sigma_j>0$ and $\sigma_j\le A\sigma_{2j}$ for all $j\ge1$, then
\[
                        \err\asymp_A \sigma_{\lfloor D\rfloor}.
\]
The constants are independent of $p$, $n$ and $\del$.
\end{theorem}

For $\sigma_j=j^{-s}$, $s>0$, the error is therefore of order $D^{-s}$.
Even the position of a single exact measurement can determine the order.
Indeed, if $\delta_j=0$ and all the other tolerances are $1/2$, then
$D=2^j+n-j$. An exact first measurement gives order $n^{-s}$,
and an exact last measurement gives order $2^{-ns}$.

For equal positive tolerances at most $1/2$, $D$ and $Z$ are comparable.
To see this, note that $L\le\logt\lceil1/\delta\rceil\le2L$, and for
each $t$,
\begin{equation}\label{eq:split}
 Z\le(n-t)L+L\logt(1+2^t/L)
    \le B_t+2^t/\ln 2.
\end{equation}
Thus $(\ln 2)Z\le D$. If $L\ge2^n$, then $D\le 2^n\le Z$ by
concavity of $\logt(1+u)$ on $[0,1]$. Otherwise take
$t=\lceil\logt L\rceil$. Then $2^t\le2L$, $L\le Z$ and
$(n-t)L\le Z$, so $D\le4Z$.

\subsection{Earlier work and the proof}
For exact information the exponential improvement over nonadaptive
continuous measurements was established by Krieg, Novak and
Ullrich~\cite{KNU}. For lower bounds, the dimension $2^t-1$ occurs
in the antipodal arguments of Colbrook~\cite[Lemmas 1.3--1.4]{ColExact},
Sadeghi~\cite[Lemmas 1.3--1.4]{Sad} and
Ullrich~\cite[Proposition 4 and Remark 5]{Ull}. The same recurrence
for dimension occurs in Gromov's multiplicative inequality for widths
\cite[p.~107]{Gro}, see also Balitskiy and Berdnikov
\cite[Theorem 2.1]{BB}.

In Lemma~\ref{lem:common} we use alternating intervals to obtain a
common admissible history on an entire fiber. Merely finding two
indistinguishable points at this stage would be insufficient, since
later measurements might separate them. To pass from a large fiber
to a lower bound on the number of further answers we use a waist
inequality of Klartag~\cite{Kl}. This last step is related to estimates
of Shi and Tsukamoto~\cite[Corollary 2.4]{ST} for fibers in a cube.
Tsukamoto~\cite[Corollary 2.4 and the proof of Theorem 3.1]{Tsu}
combines a finite-to-one map from a complex with a waist estimate.
Here the first measurements determine the fiber and the remaining
precisions bound the number of sets available to cover it.
For a covering estimate on fibers of maps between finite simplicial
complexes see Huo, Ouyang, Shi and Tsukamoto~\cite[Theorem 1.6]{HOST}.

We first prove the lower bound with positive tolerances. The upper
bound uses translated grids and the choice of a color followed by the
transmission of a cell index, as in~\cite{KNU,Colbrook}. We then
treat exact measurements by a compactness argument and give the
comparison with nonadaptive measurements for compact operators
asked about in~\cite[Remark 9]{Ull}. The last section describes the
Gaussian version of the lower bound used in the Lean proof.

\section{The lower bound}\label{sec:lower}

We say that a history is common to a subset of the input space if
\eqref{eq:legal} holds at every point of the subset for the measurements
made so far. The next lemma does not assert continuity of the map from
inputs to the actual measurement values along a run.

\begin{lemma}\label{lem:common}
Fix an algorithm and suppose that $\delta_i>0$ for $1\le i\le t$.
There exists a continuous $F:X\to\R^{2^t-1}$ such that each nonempty
fiber of $F$ has a common history of length $t$.
\end{lemma}

\begin{proof}
The claim for $t=0$ holds with a constant map. Suppose $t\ge1$ and put
$v(x)=\lambda_1(x)$. For $N=\lceil 2/\delta_1\rceil$ and $0\le j\le N$ let
\[
 r_j=-1+\frac{2j}{N},\qquad
 \theta_j(v)=\max\{1-|N(v+1)/2-j|,0\}.
\]
For each $v\in[-1,1]$ at least one weight is positive. A positive
weight implies $|v-r_j|<2/N\le\delta_1$, so $r_j$ is an admissible
answer. At most one index of each parity has a positive weight.

Fix the answer $r_j$ and apply the induction hypothesis to the
resulting strategy on $X$. This is possible on the whole domain
because every query is defined for every fixed history. Write
$F_j:X\to\R^{2^{t-1}-1}$ for the resulting map. Set
\[
 F(x)=\left(v(x),\
       \sum_{j\ {\rm even}}\theta_j(v(x))F_j(x),\
       \sum_{j\ {\rm odd}}\theta_j(v(x))F_j(x)\right).
\]
The map is continuous and has $1+2(2^{t-1}-1)=2^t-1$ coordinates.
On any fiber, $v$ and hence all the weights are constant. Choose $j$
with positive weight. The sum of the corresponding parity has a single
nonzero weight, so $F_j$ is constant there. Prepending $r_j$ to the
common history furnished by the induction hypothesis proves the claim.
\end{proof}

\begin{lemma}\label{lem:waist}
Let $K$ be the unit ball of an $m$-dimensional normed space and
$0\le d<m$. For any continuous $F:K\to\R^d$ there is a fiber $H$
which cannot be covered by fewer than $2^m9^{-d}$ translates of $K/8$.
\end{lemma}

\begin{proof}
Let $\mu$ be normalized Lebesgue measure on $K/2$. By
\cite[Theorem 5.7]{Kl} applied to the restriction of $F$ to $K/2$
with radius parameter $1/4$,
a fiber $H$ satisfies
\[
                    \mu(H+K/8)\ge 9^{-d}.
\]
For $d=0$ this holds with $H=K$.
If $H$ lies in $a$ translates of $K/8$, then $H+K/8$ lies in $a$
translates of $K/4$. Each has $\mu$-measure at most $2^{-m}$.
\end{proof}

\begin{proof}[Proof of \eqref{eq:general} for positive tolerances]
Take a minimizing $t$ in \eqref{eq:D} and set
$d=2^t-1$, $m=\lceil4D\rceil$. We have
\[
                    m>d\logt 9+B_t .
\]
Restrict the input to the first $m$ coordinates and identify its unit
ball with $K$. Apply Lemma~\ref{lem:waist} to the map given by
Lemma~\ref{lem:common}. Fix the common first $t$ answers on the
resulting fiber.

For every $i>t$ the adversary divides $[-1,1]$ into $M_i$ equal
intervals and reports the midpoint of an interval containing the
measurement value. This is admissible since $1/M_i\le\delta_i$.
The remaining history takes at most $2^{B_t}$ values, irrespective
of how the queries depend on earlier answers. If every set of inputs
in the fiber giving the same remaining history had diameter at most
$1/8$, one point from each nonempty set would give a cover forbidden
by Lemma~\ref{lem:waist}. This argument needs no measurability of
the sets of inputs yielding a history.

We have found two inputs at distance greater than $1/8$ with a common
full history. Their images under $\T$ have distance at least
$\sigma_m/8$. The reconstruction is the same for both inputs, so its
error on at least one is at least $\sigma_m/16$.
\end{proof}

\section{A reconstruction by translated grids}\label{sec:grid}

We recall a version of the encoding argument of
\cite[Algorithm 2]{KNU} and \cite[Lemma 1.2]{Colbrook}. We call a
collection of pairwise disjoint open sets a color. Sets of different
colors may intersect.

\begin{lemma}\label{lem:code}
Suppose $X$ is covered by finitely many open sets, using at most
$2^t$ colors and at most $\prod_{i>t} M_i$ sets of each color.
If $S$ has image diameter at most $b$ on each set, then
$e(S,\del)\le b$.
\end{lemma}

\begin{proof}
At a fixed history the set $K$ of inputs at which that history is
admissible is closed in $X$ by \eqref{eq:legal}. We maintain a list
of colors whose union covers $K$. To halve the list, pad with empty
colors as needed and write $U_0,U_1$ for the unions in the two halves.
The sets $K\setminus U_0$ and $K\setminus U_1$ are closed and
disjoint. Choose a continuous query on $X$ equal to $1$ on the first
and $-1$ on the second, taking values in $[-1,1]$. This is possible by
the Tietze extension theorem. Since $\delta_i<1$, a
nonnegative answer permits us to retain the second half and a negative
answer the first. The new feasible set is covered by the retained half.

After $t$ steps a single color remains. Its members partition the
current $K$ into relatively open and closed pieces. Assign a distinct
word to each piece, using alphabets of sizes $M_i$ for $i>t$.
An infinite alphabet may be replaced here by any sufficiently large
finite one. At step $i$ use equally spaced levels in $[-1,1]$ to
report the corresponding letter. For a finite $M_i$ their distance
is $2/(M_i-1)>2\delta_i$. Each letter defines a continuous function
on $K$, which extends to $X$ by Tietze. Nearest-level decoding
recovers the word. Output $S$ of any point in the indicated piece,
assigning arbitrary queries and outputs to impossible histories.
\end{proof}

\begin{lemma}\label{lem:grid}
Let $\sigma_m>0$. The ball $\B$ has an open cover with $m+1$ colors
such that $\T$ has image diameter at most $3\sigma_m$ on each member.
The number of members of each color is at most
\begin{equation}\label{eq:grid}
                (4\mathrm e^2)^m\prod_{j=1}^m\frac{\sigma_j}{\sigma_m}.
\end{equation}
\end{lemma}

\begin{proof}
Use the convention $1/\infty=0$. Put $u=\sigma_m$ and
$z_j=m^{1/p}\sigma_j x_j/u$ for $1\le j\le m$. For each of the shifts
$\theta=0,1/(m+1),\ldots,m/(m+1)$ use the color consisting of the
nonempty sets
\[
 \{x\in\B:k_j<z_j+\theta<k_j+1,\quad 1\le j\le m\},
                  \qquad k\in\Z^m.
\]
Each coordinate rules out at most one shift by falling on a boundary,
so these colors cover $\B$. Within a cell the first $m$ output
coordinates contribute at most $u$ in $\ell_p$ distance and the
remaining coordinates at most $2u$.

Write $s_j=u/\sigma_j$. As $\abs{k_j}\le\abs{z_j}+1$,
\[
        \sum_{j=1}^m s_j\abs{k_j}
           \le m^{1/p}\sum_{j=1}^m\abs{x_j}+\sum_{j=1}^m s_j
           \le 2m .
\]
Consequently the number of labels is bounded by
\[
 \mathrm e^{2m}\prod_{j=1}^m\sum_{k\in\Z}\mathrm e^{-s_j|k|}
 =\mathrm e^{2m}\prod_{j=1}^m\left(1+\frac{2}{\mathrm e^{s_j}-1}\right)
 \le \mathrm e^{2m}\prod_{j=1}^m\frac{4}{s_j},
\]
which proves \eqref{eq:grid}.
\end{proof}

\begin{proof}[Upper bound in Theorem~\ref{thm:diag}]
Let $\sigma_j\le A\sigma_{2j}$. Then
\[
 \sum_{j=1}^m\logt\frac{\sigma_j}{\sigma_m}
 \le(\logt A)\sum_{j=1}^m\lceil\logt(m/j)\rceil
 \le m(1+\logt\mathrm e)\logt A ,
\]
where we used $m!\ge(m/\mathrm e)^m$. Thus the base-two logarithm of
\eqref{eq:grid} is at most $C_A m$, where
$C_A=\logt(4\mathrm e^2)+(1+\logt\mathrm e)\logt A\ge4$.
If $D\ge4C_A$, choose $t$ such that $D/4\le 2^t\le D/2$
and put $m=\lfloor D/(2C_A)\rfloor$. Then $m+1\le2^t$ and
$B_t\ge D-2^t\ge C_A m$. The two lemmas give $\err\le3\sigma_m$.
Since $m\ge D/(4C_A)$, boundedly many applications of the doubling
condition compare $\sigma_m$ to $\sigma_{\lfloor D\rfloor}$.
If $D<4C_A$, use the zero reconstruction and the same comparison
starting at $\sigma_1$. The doubling condition also compares
$\sigma_{\lceil4D\rceil}$ to $\sigma_{\lfloor D\rfloor}$ in the
lower bound.
\end{proof}

\begin{proof}[Proof of Theorem~\ref{thm:sob}]
The lower bound in \eqref{eq:general} gives
$e_n(T,\delta)\ge1/(16\lceil4D\rceil)\ge1/(320 Z)$, which suffices.
For the upper bound put $m=\lfloor Z/11\rfloor$. If $m=0$, use zero.
Otherwise take $t=\lfloor\logt m\rfloor+1$. Since
$Z\le 2^n/\ln 2$, we have $t\le n$. Also $m+1\le 2^t\le 2m$ and
\eqref{eq:split} gives
\[
                     B_t\ge Z-2\cdot 2^t\ge7m.
\]
For $\sigma_j=1/j$ the count in \eqref{eq:grid} is at most
$(4\mathrm e^3)^m<2^{7m}$. The error is therefore at most
$3/m\le66/Z$, since $Z<11(m+1)\le22m$.
\end{proof}

\section{Exact measurements and finite covers}\label{sec:exact}

We now remove the positivity condition on the noise in
Theorem~\ref{thm:diag}. It suffices to do so on a finite-dimensional
ball. The following description also explains why, on compact domains,
a positive tolerance enters only through $\lceil1/\delta_i\rceil$.

Let $X$ be compact metric and let $S:X\to Y$ be continuous. For each
exact step choose a finite integer $M_i\ge2$. At every other step use
$M_i=\lceil1/\delta_i\rceil$ as before. Index a finite cover of $X$
by the words $w\in\prod_{i=1}^n\{1,\ldots,M_i\}$, allowing empty
members. We impose the condition
\begin{equation}\label{eq:path}
 U_v\cap U_w\ne\varnothing,\quad v\ne w
 \quad\Longrightarrow\quad |v_j-w_j|=1
 \quad\text{for }j=\min\{i:v_i\ne w_i\}.
\end{equation}
For $E\subset Y$ write $\rad(E)=\inf_{y\in Y}\sup_{z\in E}d_Y(z,y)$
and set $\rad(\varnothing)=0$.

\begin{proposition}\label{prop:cover}
The error $e(S,\del)$ equals the infimum of
$\max_w\rad(S(U_w))$ over the choices of the finite alphabets at
the exact steps and the open covers satisfying \eqref{eq:path}.
The same holds for closed covers.
\end{proposition}

\begin{proof}
Fix a strict bound $R$ on the error. A finite closed cover with all
the indicated radii less than $R$ can be enlarged to an open one
with the same properties. In fact, put each closed set inside the
inverse image of a suitable open ball of radius less than $R$,
and preserve each required disjointness by compactness. The same
argument enlarges a cover of a closed subspace to a cover of some
open neighborhood in $X$. Conversely a finite open cover of a compact
metric space has a closed shrinking.

Suppose first that an algorithm has error strictly less than $R$.
We construct a closed cover by induction on $n$. For $n=0$ there
is a single member. If $\delta_1>0$, subdivide $[-1,1]$ into
$M_1$ consecutive closed intervals of equal length. Apply induction
on each nonempty inverse image under $\lambda_1$, using the midpoint
as the first reply. Only consecutive intervals can meet. If later
exact steps require different alphabet sizes in the various
subproblems, use their maxima and pad the covers with empty sets.

If $\delta_1=0$, apply induction on each nonempty fiber
$\lambda_1^{-1}(a)$ with first reply $a$. Enlarge its cover as above.
The resulting union contains the inverse image of an interval
about $a$, since the image of its compact complement misses $a$.
The range of $\lambda_1$ is compact, so we can subdivide $[-1,1]$
into finitely many consecutive closed intervals of equal length
such that the intersection of each with the range lies in one of
these neighborhoods of values. For each nonempty inverse image
restrict the corresponding enlarged cover to it and shrink there.
As in the noisy case, pad the finitely many resulting alphabets.
This step uses the covers on individual fibers only to construct
a cover of $X$ and does not require continuity of the algorithm
in the first reply.

Conversely suppose we have an open cover as in the statement.
For a prefix $u$ let $V_u$ be the union of the members with that
prefix. After a history with decoded prefix $u$ we keep the closed
feasible set $K$ inside $V_u$. Take a partition of unity on $K$
subordinate to the child unions $V_{uj}$. Any two positive weights
at a point have consecutive indices by \eqref{eq:path}. Label the
children by equally spaced levels in $[-1,1]$, take their weighted
average and extend to $X$ by Tietze. The level spacing is greater
than $2\delta_i$ at the current step $i$. A nearest level to
the reported value thus has positive weight at the true input,
including in the case of a tie. The feasible set stays inside
the chosen child union. At a leaf use a center with error below $R$.
There are only finitely many leaves, so the overall error is
strictly below $R$. Taking infima proves the assertion.
\end{proof}

\begin{proof}[Completion of Theorem~\ref{thm:diag}]
It remains to prove the lower bound when some steps are exact.
Restrict as before to the compact unit ball on the first
$m=\lceil4D\rceil$ coordinates. For every $R$ strictly larger than the
error of the restricted algorithm, Proposition~\ref{prop:cover}
gives an algorithm with error less than $R$ in which each exact
step has been replaced by a positive tolerance $1/M_i$. This can
only decrease $D$. Applying the positive-tolerance proof on the same
$m$-dimensional ball gives $R\ge \sigma_m/16$. Let $R$ decrease to
the original error.
\end{proof}

\begin{corollary}\label{cor:compact}
Write $e^{\AD}_n(S)$ and $e^{\NA}_k(S)$ for the errors with exact
adaptive and nonadaptive continuous measurements, respectively.
For continuous $S$ on a compact metric space, and also for the restriction of a compact
linear operator $S:X\to Y$ between Banach spaces to the closed unit
ball of $X$,
\[
                         e^{\NA}_{2^n-1}(S)\le e^{\AD}_n(S).
\]
\end{corollary}

\begin{proof}
In the compact case take any strict target above $e^{\AD}_n(S)$.
As in the preceding proof it can be met with positive tolerances.
Use the coordinates of Lemma~\ref{lem:common} for $t=n$ as
nonadaptive measurements. For every fiber use the reconstruction
at one common admissible history. Real-valued measurements can always
be made bounded by postcomposition with a continuous injection
$\R\to(-1,1)$.

For a compact operator let $K=\overline{S(B_X)}$. Given $\eta>0$,
cover $K$ by finitely many open $\eta$-balls centered at $Sx_j$,
$x_j\in B_X$. For a subordinate partition of unity $(w_j)$, the
continuous map $P(y)=\sum_j w_j(y)x_j$ takes $K$ into $B_X$ and
satisfies $\norm{SP(y)-y}\le\eta$. Precomposing adaptive measurements
with $P$ gives a recovery algorithm for the inclusion of $K$ into $Y$ with at
most $\eta$ additional error. Apply the compact case and precompose
the resulting nonadaptive measurements with $S$. Let $\eta$ tend
to zero.
\end{proof}

Ullrich~\cite[Corollary 8]{Ull} proves the comparison for bounded
linear maps between Hilbert spaces. Corollary~\ref{cor:compact}
treats the compact case of the Banach space question in his Remark~9.
The argument does not apply to arbitrary bounded operators between
Banach spaces.

\section{A Gaussian proof and the formalization}\label{sec:lean}

We include a second proof of the lower bound in
Theorem~\ref{thm:sob}. It uses the Gaussian waist theorem, for which
a formal proof is available~\cite{Ak}. In particular the verification
of \eqref{eq:joint} does not require a formalization of
Lemma~\ref{lem:waist} for general norms.

Take a minimizing $t$ in \eqref{eq:D}. Put $k=2^t$, $m=\lceil64D\rceil$,
$R=4\sqrt m$ and $r=\sqrt m/4$. Map $\R^m$ into the first $m$
coordinates of $X$ by
\[
                            z\longmapsto\frac{z}{\max(R,\norm z_2)} .
\]
Apply Lemma~\ref{lem:common} to the pulled-back strategy and append
a zero coordinate, giving a continuous map from $\R^m$ to $\R^k$.
By Gromov's Gaussian waist theorem~\cite{GG}, in the form of
\cite[Theorem 1.1]{Kl}, there is a fiber
$H$ such that
\[
                   \gamma_m(H+rB_2^m)\ge\gamma_k(rB_2^k),
\]
where $\gamma_j$ is standard Gaussian probability on $\R^j$ and
$B_2^j$ is the Euclidean unit ball.

For the standard Gaussian density $\varphi_j$ we have
$\varphi_j(z)\le\mathrm e^{-3j/2}\varphi_j(z/2)$ when
$\norm z_2\ge 2\sqrt j$. Integration gives
\[
       \gamma_j\{\norm z_2>2\sqrt j\}
          \le (2\mathrm e^{-3/2})^j\le 2^{-j}.
\]
Since $r\ge2\sqrt k$ the neighborhood of $H$ has measure at least
$1/2$. In particular $H$ is nonempty. At least $1/4$ of the Gaussian mass lies both in this
neighborhood and in $2\sqrt m B_2^m$. The corresponding points of
$H$ lie in $RB_2^m$.

Fix the common first $t$ answers and use the midpoint adversary from
Section~\ref{sec:lower}. If each class of points of $H\cap RB_2^m$
with the same remaining answers had diameter at most $r$, the mass
just found would be covered by $2^{B_t}$ balls of radius $2r$.
For any center $c$, the inequality
$\varphi_m(z)\le \mathrm e^{m/2}\varphi_m(2(z-c))$ on such a ball
bounds its measure by $(\sqrt{\mathrm e}/2)^m$. But
\[
                2^{B_t}(\sqrt{\mathrm e}/2)^m
                   \le 2^{B_t-m/4}<1/4 .
\]
Thus two inputs with a common history have distance greater than
$r/R=1/16$ on the input ball. Their images under $T$ have distance
greater than $1/(16m)$. The two inputs give the same reconstruction,
so one of the two errors is at least $1/(32m)$. As $m\le65D\le260Z$, this proves the lower
bound in \eqref{eq:joint}.

\subsection*{Scope of the verification}
The ancillary files contain the Lean~4 proof of
Theorem~\ref{thm:sob} for the stated real sequence spaces.
The formalization proves both inequalities and the existence
of a strategy attaining the upper estimate. It uses Akopyan's
formalization of the Gaussian waist theorem~\cite{Ak}.
The files include the dependency versions and a check of the expanded
statement, with coordinates numbered from zero. The interval of
tolerances, arbitrary dependence on past reports and quantification
over all admissible histories are part of the formal statement.
The Lean proof uses the Gaussian argument in this section in place
of Lemma~\ref{lem:waist}. It also gives the lower bound
$\sigma_{\lceil64D\rceil}/32$ on $\ell_2$ for positive tolerances.
The general $\ell_p$ estimates in Theorem~\ref{thm:diag} and
Lemmas~\ref{lem:waist} and~\ref{lem:grid}, and the results of
Section~\ref{sec:exact}, are proved here on paper.

\section*{Use of AI}
This work was prepared with the assistance of a multi-agent system
using models from OpenAI, Anthropic, and Google.

\end{document}